\documentclass[aps,twocolumn,superscriptaddress]{revtex4-2}

\usepackage{amsmath,amssymb}
\usepackage{mathrsfs}
\usepackage{graphics,graphicx}
\usepackage{dcolumn,bm}
\usepackage{breqn}
\usepackage{psfrag}
\usepackage{color}
\usepackage{appendix}
\usepackage[normalem]{ulem}
\usepackage{enumitem}

\usepackage{amsmath,amssymb}
\usepackage{graphics,graphicx}
\usepackage{dcolumn,bm}
\usepackage{psfrag}
\usepackage{enumerate}

\newcommand{\cu}
{\affiliation{Department of Physics, University of Calcutta,
92 Acharya Prafulla Chandra Road, Kolkata 700009, India.}}

\begin{document}
\title{On the utility of inequality measures  of  spin histories: universal features and more  }
\author{Amit Pradhan}
\author{Parongama Sen}
\cu

\date{\today}
\begin{abstract}
We investigate inequality in local spin and opinion histories considering some prototype models, following a quench from a highly disordered initial state. A virtual walker is associated with each spin/opinion variable and treating its absolute displacement $|x|$ as a local wealth variable, we calculate the Gini ($G_x$) and Kolkata ($K_x$) indices. For zero-noise dynamics, two distinct temporal regimes emerge: in the early-time coarsening regime, the inequality exponents are related to the persistence exponent, while at late times, $G_x$ exhibits a $1/t$ decay, shown analytically. In the disordered regime, which is obtained beyond a threshold value of the noise, the indices attain the universal exact values $G_x=\sqrt{2}-1$ and $K_x=0.648$. In two dimensions, $G_x$ captures critical behavior through Binder-like finite-size scaling, allowing the critical point and correlation-length exponent $\nu$ to be determined. Furthermore,  a power law form of the Lorenz curve obtained numerically, reveals a universal nonlinear relation between $G_x$ and $K_x$ that deviates significantly from linearity beyond $G_x\approx0.6$. At their crossing point, $G_x=K_x\approx0.86$, as has been observed in many real systems.
\end{abstract}
\maketitle

Economic inequality exists in almost all societies and there are continuing efforts to reduce it. In this context, different measures of inequality have been proposed. 
The Gini index ($G$) has conventionally been used to characterize economic inequality \cite{Gini,Bikash,Asim,Arnab}. In short, one calculates the  cumulative population fraction $p$, ranked according to their income and  the cumulative incomes ($\mathcal{L}(p)$) is plotted against $p$ to obtain the Lorenz curve \cite{Lorenz}.  $G$ is precisely twice the area enclosed between this curve and the straight line $\mathcal{L}(p)=p$, also called the equality line. $G$  lies between zero (for perfect equality) and unity (complete inequality when a single agent holds all the money). Subsequently another index,  the Kolkata index $K$ was introduced as the value of $p$ where the straight line $1-p$ meets the Lorenz curve, i.e., $1-K = \mathcal{L}(K)$, which identifies the fraction $K$ of the population possessing  fraction $1-K$ of the total income \cite{Asim}. This bears direct correspondence with the so called 80-20 Pareto law.
The Gini and Kolkata indices have been calculated for many real systems as well as in many models \cite{joseph,Suchismita,Ruz,arnab,asim2026} based on some appropriate quantity that is not equally distributed. The estimates have been made using numerical methods only to the best of our knowledge. 

Several observations indicated universality regarding the behavior of the two indices. 
For models constructed to mimic  physical processes depicting  breakdown phenomena, it was found that Gini and Kolkata indices show very similar values close to the criticality \cite{Soumyajyoti}. On the other hand $G$ and $K$ were shown to enjoy a 
linear relationship for small $G$ \cite{arnab,asim2026}, assuming that the Lorenz curve is a  polynomial of degree two. This relation was also observed to be valid for real data, in fact, surprisingly, even up to  $G$ values close to 0.6.

In recent years, the role of the Gini index in estimating  critical exponents and characterising the phase transitions in models appropriate for 
physical systems, including the Ising, site percolation, fiber bundle models and Vicsek model, has been demonstrated \cite{soumyaditya,Das2025,Kandalam}. These calculations were based on global properties of the system, with the Gini index obtained from the time series of the fluctuating global order parameter. More recently, the applicability of the Gini index has been extended to multi-parameter systems, where it provides a unified description by reducing critical phase surfaces to single-parameter transition points \cite{Das2025}. 


In this letter, following the virtual walk representation in spin/opinion models  \cite{Drouffe,Pratik,Kathakali,Surajit,Amit}, we define a Gini index $G_x$ from the distances $x$ traveled by virtual walkers associated with individual spins or opinions. We study the binary Ising model and the Biswas-Chatterjee-Sen (BChS) opinion dynamics model with three opinion states \cite{BChSreview} in dimension $d=1$ and $2$.  We analytically calculate $G_x$ in certain limits. We show that, at zero noise, $G_x$ captures the early time coarsening dynamics in both models, with its plateau value determined by the corresponding persistence exponent. In two dimensions, $G_x$ can also be calculated exactly in the disordered phase and captures critical behavior, allowing us to locate the critical point and estimate the correlation-length exponent through finite-size scaling. Finally, an analysis of the Lorenz curve gives an exact relation between $G_x$ and the Kolkata index $K_x$, valid for all values of $G_x$.



The systems are initially prepared in fully disordered states and quenched to the control parameter of interest. In the Ising model, spins $s_i=\pm 1$ evolve through Glauber dynamics. In the BChS model, opinions $o_i = +1,-1,0$, initially chosen with equal probability, evolve according to $o_i(t+1) = o_i(t) + \mu_{ij} o_j(t)$, where $\mu_{ij}=+1$ and $-1$ with probabilities $1-\rho$ and $\rho$, respectively. Using the generic notation $\zeta_i(t)$ for the local variable $s_i$ or $o_i$, we associate a virtual walker with each site, whose displacement evolves as
    $x_i(t+1) = x_i(t) + \zeta_i(t+1)$,
with $x_i(0) = \zeta_i(0)$. Thus, $x_i(t)$ records the accumulated history of the local spin or opinion at site $i$ up to time $t$. We consider the non-negative displacement $w_i = |x_i|$ as the analogue of income. Arranging the $w_i$'s in ascending order, we construct the Lorenz curve $\mathcal{L}(p)$, which gives the fraction of the total displacement accumulated by the lowest fraction $p$ of the population. The Gini and Kolkata indices are then defined as
\begin{equation}
\label{Def_Gini}
G_x = 1-2\int_0^1 \mathcal{L}(p)\,dp, \quad \mathcal{L}(K_x) = 1-K_x.
\end{equation}
In simulations, $G_x$ is calculated using the standard discrete expression
\begin{equation}
\label{Gini_discrete_formula}
G_x= \frac{1}{N\sum_{i=1}^{N} w_{i}}\sum_{i=1}^{N}(2i-N-1)\,w_{i},
\end{equation}
where $N$ is the total number of sites.





\textit{General scaling form}: Let $\tilde{P}(x,t)$ be  the probability distribution of the displacement $x$ of the virtual walkers at time $t$. For the models considered here, $\tilde{P}(x,t)$ is symmetric. We conjecture the two-variable scaling form of $\tilde{P}(x,t)$ as 
\begin{equation}
\label{general_scaling_form}
    \tilde{P}(x,t) = \frac{1}{b(t)}\mathcal{F}\left(\frac{x}{b(t)},\frac{t}{\tau}\right),
\end{equation}
where $b(t)$ is the characteristic displacement scale, $\tau$ is the time to reach the steady state, and $\mathcal{F}(s,u)$ is a normalized symmetric scaling function, with $s=x/b(t)$ the signed scaled displacement and $u = t/\tau$. In particular,
\begin{equation}
    \int_{-1}^{1}\mathcal{F}(s,u)ds = 1, \quad \mathcal{F}(s,u) = \mathcal{F}(-s,u).
\end{equation}

For $t\ll \tau$ or $u\ll 1$, the walkers do not feel the finite system size and the dependence on $u$ becomes irrelevant. 
Since the inequality measures are defined in terms of the absolute displacement $w=|x|$, its probability distribution is $P(w,t) = 2\tilde{P}(|x|=w,t)$. Introducing the scaled displacement $y=w/b(t)\geq 0$, and defining $q(y,u) = 2\mathcal{F}(y,u)$, we have $\int_{0}^{y_{max}} q(y,u)dy$ = 1, where $y_{max} = w_{max}/b(t) = t/b(t)$, since the maximum possible displacement at time $t$ is $w_{max} = t$ (for unit walker speed).  The cumulative population fraction and the corresponding Lorenz curve are then given by
\begin{equation}
\label{popu_frac}
    p(y,u) = \int_{0}^{y} q(z,u) dz, \quad \mathcal{L}(y,u) = \frac{\int_{0}^{y}zq(z,u)dz}{\int_{0}^{y_{max}}zq(z,u)dz}. 
\end{equation}
The Gini index, which measures the inequality in the displacement distribution, using Eq. (\ref{Def_Gini}), consequently reads
\begin{equation}
\label{Gini_gen_formula}
  G_x(u) = 1 - 2 \int_{0}^{y_{max}}  \mathcal{L}(y,u)q(y,u)dy.
\end{equation}
 The Kolkata index is defined through $\mathcal{L}(K_x,u) = 1-K_x(u)$. If $y_K$ denotes the scaled displacement at the Kolkata point, then
\begin{equation}
    K_x(u) = \int_{0}^{y_K} q(z,u) dz,\quad \text{with} \quad \mathcal{L}(y_K,u) = 1- K_x(u).
\end{equation}
These expressions show that the characteristic displacement scale $b(t)$ does not appear in the  Lorenz curve and, consequently, in neither inequality indices. Thus, $G_x$ and $K_x$ depend only on the shape of the scaled displacement distribution, rather than its overall scale.

\textit{Early time behavior of inequality in absence of noise}: We now apply this framework to the coarsening dynamics of the Ising and BChS models in one and two dimensions at $T=0$ and $\rho=0$, respectively. 
For both models, the coarsening regime corresponds to $t\ll \tau \sim L^2$, or $u\ll 1$. In this limit, for the Ising Glauber model, the scaling function becomes independent of $u$ and takes the persistence-controlled form \cite{Drouffe,Amit}
\begin{equation}
    \mathcal{F}(s,u\to 0) = F_{\text{coars}}(s) =  A(1-s^2)^{\theta-1}, \quad |s|\leq 1,
    \label{scaling_pers}
\end{equation}
where $\theta$ is the persistence exponent and $A$ is the normalization constant. Since, in this regime, the characteristic displacement scale grows ballistically as $b(t) \sim t$ \cite{Drouffe,Amit}, the upper cutoff of the scaled displacement becomes $y_{max} = 1$.
Substituting Eq. (\ref{scaling_pers}) into the general expressions derived above, we obtain time-independent plateau values of the Gini and Kolkata indices, denoted by $G_x^{(0)}$ and $K_x^{(0)}$, respectively. The corresponding cumulative population fraction is therefore
\begin{equation}
\label{pop_frac}
    p(y) = \frac{\int_{0}^{y}(1-z^2)^{\theta-1}dz}{\int_{0}^{1}(1-z^2)^{\theta-1}dz}.
\end{equation}
Similarly, The Lorenz curve takes the simple form
\begin{equation}
\label{parametric_Lorenz_curve}
    \mathcal{L}(y) = \frac{\int_{0}^{y}z(1-z^2)^{\theta-1}dz}{\int_{0}^{1}z(1-z^2)^{\theta-1}dz}= 1-(1-y^2)^{\theta}.
\end{equation}
Substituting this expression into the general expression for the Gini index [Eq. (\ref{Gini_gen_formula})] and evaluating the integral gives
\begin{equation}
\label{Gini_exp_T=0}
    G_x^{(0)} = 2\frac{\Gamma(2\theta)\Gamma\left(\theta+\frac{1}{2}\right)}{\Gamma\left(2\theta+\frac{1}{2}\right)\Gamma(\theta)}-1.
\end{equation}
The Kolkata index follows from its defining equation $\mathcal{L}(K_x^{(0)}) = 1-K_x^{(0)}$. Using the Lorenz curve above, we obtain
\begin{equation}
\label{K_x_exp}
    K_x^{(0)} = (1-y_K^2)^\theta,
\end{equation}
where $y_K$ is determined implicitly by
\begin{equation}
\label{K_x_trans_eq}
    \frac{\int_{0}^{y_K}(1-z^2)^{\theta-1}dz}{\int_{0}^{1}(1-z^2)^{\theta-1}dz} = (1-y_K^2)^\theta.
\end{equation} 
Hence, in the coarsening regime, both inequality measures depend solely on the persistence exponent: $G_x^{(0)}=G(\theta)$ and $K_x^{(0)}=K(\theta)$. In particular, the one-to-one relation $G_x^{(0)}=G(\theta)$ can be numerically inverted to obtain the persistence exponent directly from the Gini plateau, $\theta = G^{-1}[G_x^{(0)}]$, without directly measuring persistence probabilities.


\textit{Late-time behavior :} At late times, $t\gg \tau$, or equivalently $u=t/\tau\gg 1$, we investigate the asymptotic behavior of the system. At zero noise or sufficiently far below criticality, the distribution of absolute displacement becomes sharply concentrated around its typical value $|x|_{\text{typ}}= m_{eq}(\eta)t$ at large times \cite{Drouffe,Amit,Kathakali}, where $\eta$ represents the noise parameter of the respective system. To characterize fluctuations around this value, we introduce the dimensionless displacement deviation $r = (m_{eq}(\eta)t-|x|)/\tau = u(y_0-y)$ where $y_0 = m_{eq}(\eta)$. For large $u$, we find that the distribution of this boundary-layer variable approaches a normalized limiting distribution $\phi(r)$, independent of $u$. Using probability conservation, the corresponding scaled displacement distribution is $q(y,u) = u \phi[u(y_0-y)] = u\phi(r)$.

The cumulative population fraction is then $p(y,u) = A(r)$, where $A(r) = \int_{r}^{\infty}\phi(s) ds$. Thus, $r$ can be expressed as a function of $p$ through $A[r(p)] = p$. Substituting the boundary-layer distribution into the Lorenz curve and and expanding in powers of $1/u$, we obtain
\begin{equation}
    \mathcal{L}(p,u) = p + \frac{1}{uy_0}\left[\langle r\rangle p - B\left(r(p)\right)\right] + \mathcal{O}\left[(uy_0)^{-2}\right].
\label{lp_lownoise}
\end{equation}
where $B(r) = \int_{r}^{\infty}s\phi(s) ds$ and $\langle r\rangle = \int_{-\infty}^{\infty}r\phi(r) dr$. The leading term in Eq. (\ref{lp_lownoise}), which is linear in $p$, gives a vanishing contribution to $G_x$. Retaining the next-order correction term of $\mathcal{O}(1/u)$, we obtain
\begin{equation}
\label{steady state Gini}
    G_x(t) = C_{\phi}\frac{\tau}{m_{eq}(\eta)t} + \mathcal{O}\left[\frac{\tau^2}{(m_{eq}(\eta))^2t^2}\right],
\end{equation}
where $C_{\phi} = \frac{1}{2}\int_{-\infty}^{\infty}\int_{-\infty}^{\infty}|r-s|\phi(r)\phi(s) dr ds$. Thus, away from criticality, the Gini index decays asymptotically to zero as $1/t$. The details of the calculations are given in SIII of the Supplemental  materials (SM).

Near criticality, the distribution of absolute displacements $|x|$ (or scaled absolute displacements $y$) remains broad even at large times \cite{Drouffe,Amit,Kathakali}, and hence the above asymptotic description no longer applies. We therefore rely on numerical results in this region.

\begin{figure*}
    \centering
    \includegraphics[width=\textwidth]{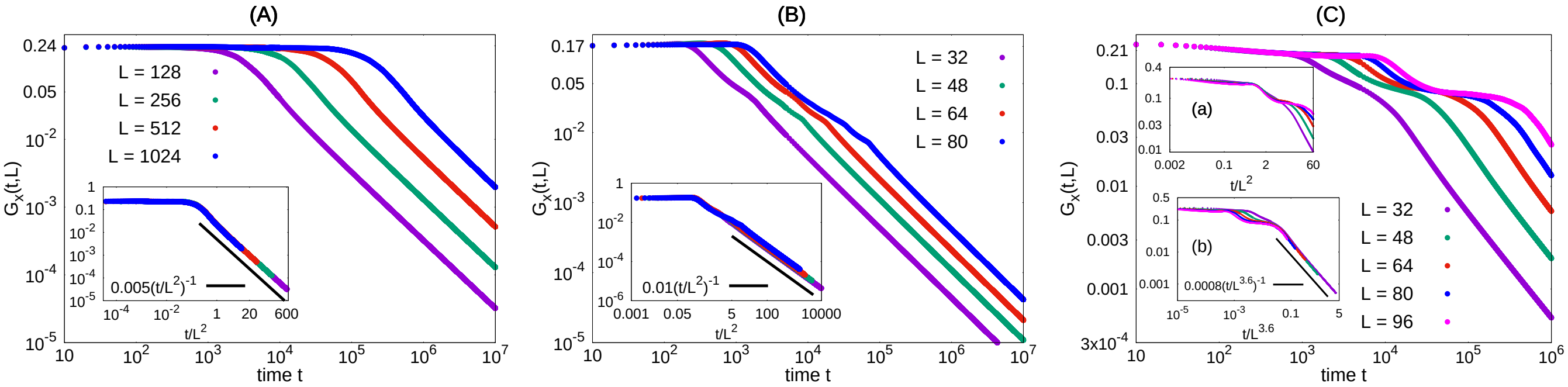}
    \caption{Time evolution of the displacement Gini index $G_x(t,L)$ for different system sizes $L$ in (A) the 1$d$ Ising model at $T=0$, (B) the 2$d$  Ising model at $T=0$, and (C) the 2$d$ BChS model at $\rho=0$, shown on a log-log scale. All three models exhibit an $L$-independent plateau in the normal coarsening regime, consistent with Eq. (\ref{Gini_exp_T=0}). The insets in (A) and (B) show data collapse using the scaled time $t/L^2$, followed by a long-time decay $G_x(t)\sim L^2/t$, consistent with Eq. (\ref{steady state Gini}). For the BChS model (C), inset (a) shows data collapse using $t/L^2$ in the anomalous regime $\tau_1<t<\tau_2\sim L^{3.6}$, while inset (b) shows collapse using $t/L^{3.6}$ for $t>\tau_2$, with a long-time decay $G_x(t)\sim L^{3.6}/t$, consistent with Eq. (\ref{steady state Gini}).}
    \label{gini_vs_time}
\end{figure*}

We now present the simulation results and compare them with the theoretical predictions. Figures \ref{gini_vs_time}(A), \ref{gini_vs_time}(B) show the time evolution of  $G_x(t,L)$  for the $1d$ and $2d$ Ising models at $T=0$ respectively. In the coarsening regime, $t \ll L^2 $, both exhibit a well-defined plateau. Using the exact persistence exponent $\theta = 3/8$ \cite{Derrida} in $1d$, and $\theta \simeq 0.2$ \cite{Jain,Blanchard} in $2d$, Eq. (\ref{Gini_exp_T=0}) predicts $G_x^{(0)} \simeq 0.2429$ and $0.1738$ respectively, in excellent agreement with simulations. At late times, the finite size effects becomes prominent, and the data for different system sizes collapse when plotted against $t/L^2$, as shown in the insets,   demonstrating the decay $G_x(t) \sim L^2/t$, consistent with Eq. (\ref{steady state Gini}). Similarly, Eqs. (\ref{K_x_exp})-(\ref{K_x_trans_eq}) yield $K_x^{(0)}\simeq 0.5825$ and $0.5551$ for the $1d$ and $2d$ Ising models, respectively, in agreement with simulations.

The $1d$ BChS model at $\rho =0$ exhibits dynamics similar to the $1d$ Ising Glauber model at $T=0$, as stable $\pm 1$ domains form and zero opinions remain confined to short-lived interfacial regions. Its effective dynamics therefore map onto annihilating diffusing walkers. We therefore   focus on the $2d$ case. Figure \ref{gini_vs_time}(C) shows $G_x(t,L)$ for different system sizes for the $2d$ BChS model. The $2d$ BChS model exhibits two-stage coarsening, with characteristic timescales, $\tau_1 \sim L^2$ and $\tau_2 \sim L^{3.6}$ \cite{Sudip}. In the normal coarsening regime, $t \ll \tau_1$, a Gini plateau is observed, with Eq. (\ref{Gini_exp_T=0}) predicting $G_x^{(0)} \simeq 0.206$ using the persistence exponent $\theta \simeq 0.27$ \cite{Sudip}, again in excellent agreement with simulations. In the anomalous regime, $\tau_1<t<\tau_2$, the data show a good collapse when plotted against $t/L^2$ [inset (a) of Fig. \ref{gini_vs_time}(C)]. Finally, for $t\gtrsim \tau_2$, the data collapse against $t/L^{3.6}$, with $G_x(t) \sim L^{3.6}/t$ [inset (b) of Fig. \ref{gini_vs_time}(C)], consistent with Eq. (\ref{steady state Gini}), and the late-time characteristic scale $\tau_2 \sim L^{3.6} $.

\textit{Gaussian phase}: We next discuss the other extreme limit, where the system is in the disordered phase, namely for $T>T_c$ in the Ising model and $\rho>\rho_c$ in the BChS model. In this regime, the local variables exhibit short-ranged, exponentially decaying temporal correlations, characterised by a finite correlation time $\tau_c$ \cite{Drouffe} independent of the system size. Thus, for times $t\gg \tau_c$, the virtual walkers therefore exhibit ordinary diffusive motion, so that the characteristic scale grows as $b(t) \sim t^{1/2}$. The displacement distribution consequently approaches the Gaussian form \cite{Drouffe,Amit,Kathakali} 
 \begin{equation}
    \tilde{P}(x,t) = \frac{1}{\sqrt{4\pi Dt}}\exp\left(-\frac{x^2}{4Dt}\right),
\end{equation}
where $D$ is the effective diffusion constant. To analyse the inequality measures, we introduce the scaled absolute displacement $y = |x|/\sqrt{4Dt}$. At finite times, its accessible range is bounded by $0\leq y\leq y_{max} = \sqrt{t/4D}$. The corresponding cumulative population fraction and Lorenz curve, incorporating this finite-time cutoff, are given by
\begin{equation}
 p(y,t) = \frac{\text{erf}(y)}{\text{erf}(y_{max})}, \quad \mathcal{L}(y,t) = \frac{1-e^{-y^2}}{1-e^{-y_{max}^2}}.
\end{equation}
The resulting finite-time expressions for the Gini and Kolkata indices are derived in SIV of the SM. In the asymptotic limit $t\to \infty$, $y_{max}\to \infty$ and $\text{erf}(y_{max})\to 1$, and the cutoff-dependent expressions reduce to the standard half-Gaussian results, yielding
\begin{equation}
G_x(\infty)=\sqrt{2}-1\simeq 0.4142, \quad K_x(\infty)\simeq 0.648.
\end{equation}
Therefore, whenever the displacement distribution is Gaussian, the inequality measures approach the universal values, $G_x = \sqrt{2}-1 = 0.414$ and $K_x = 0.648 $ in the long time limit, irrespective of the diffusion constant or the microscopic model.

\begin{figure}[h]
\centering
\includegraphics[ width=\linewidth]{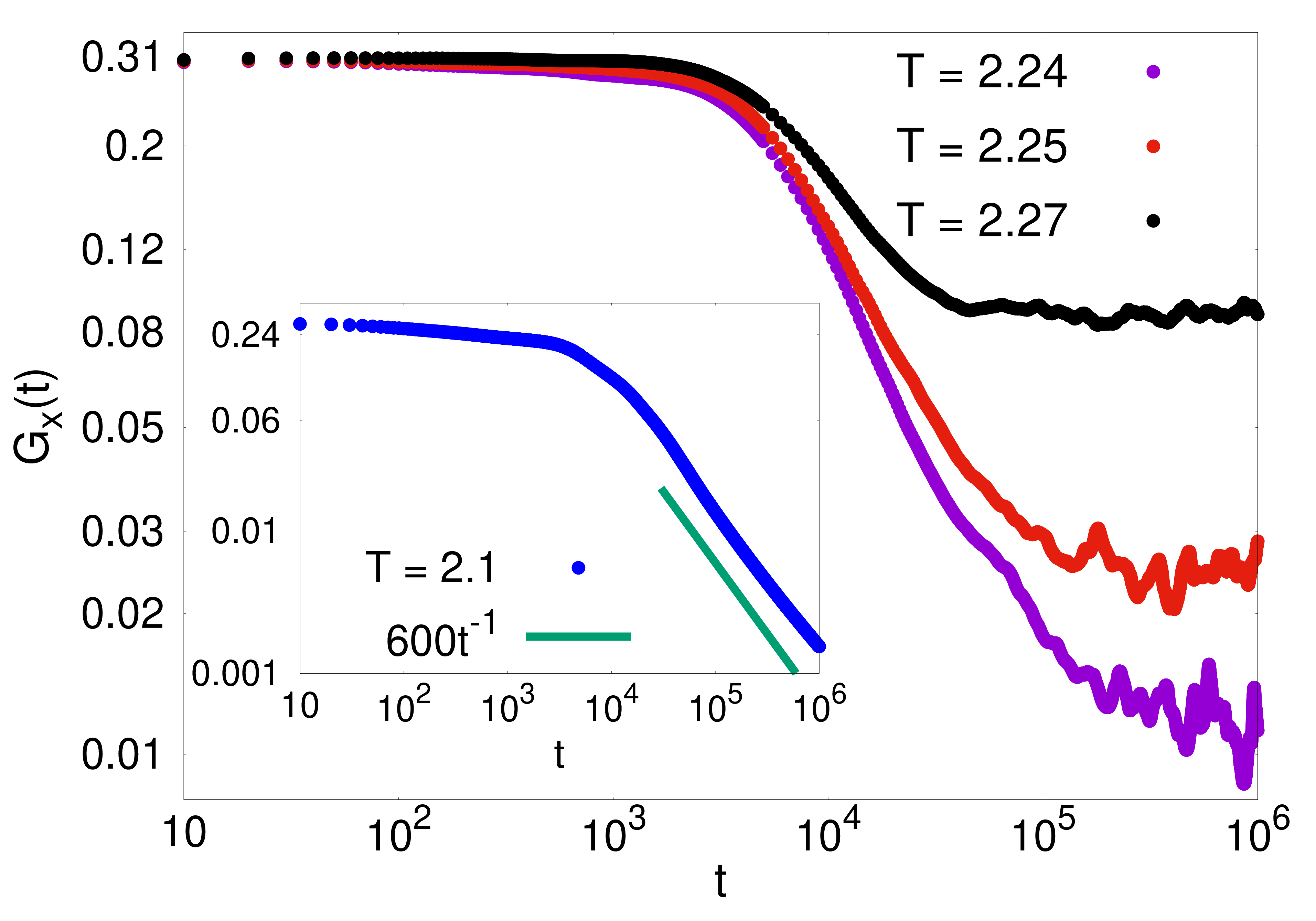} 
\caption{The time evolution of the Gini index, $G_x(t)$, is plotted for $T=2.24,2.25$ and $2.27$ for the two-dimensional Ising model with $L=96$. The inset shows the time evolution of $G_x(t)$ for $T=2.1$ for the same system.}
\label{gini_vs_time_finite_T}
\end{figure}
\begin{figure}[h]
\centering
\includegraphics[ width=\linewidth]{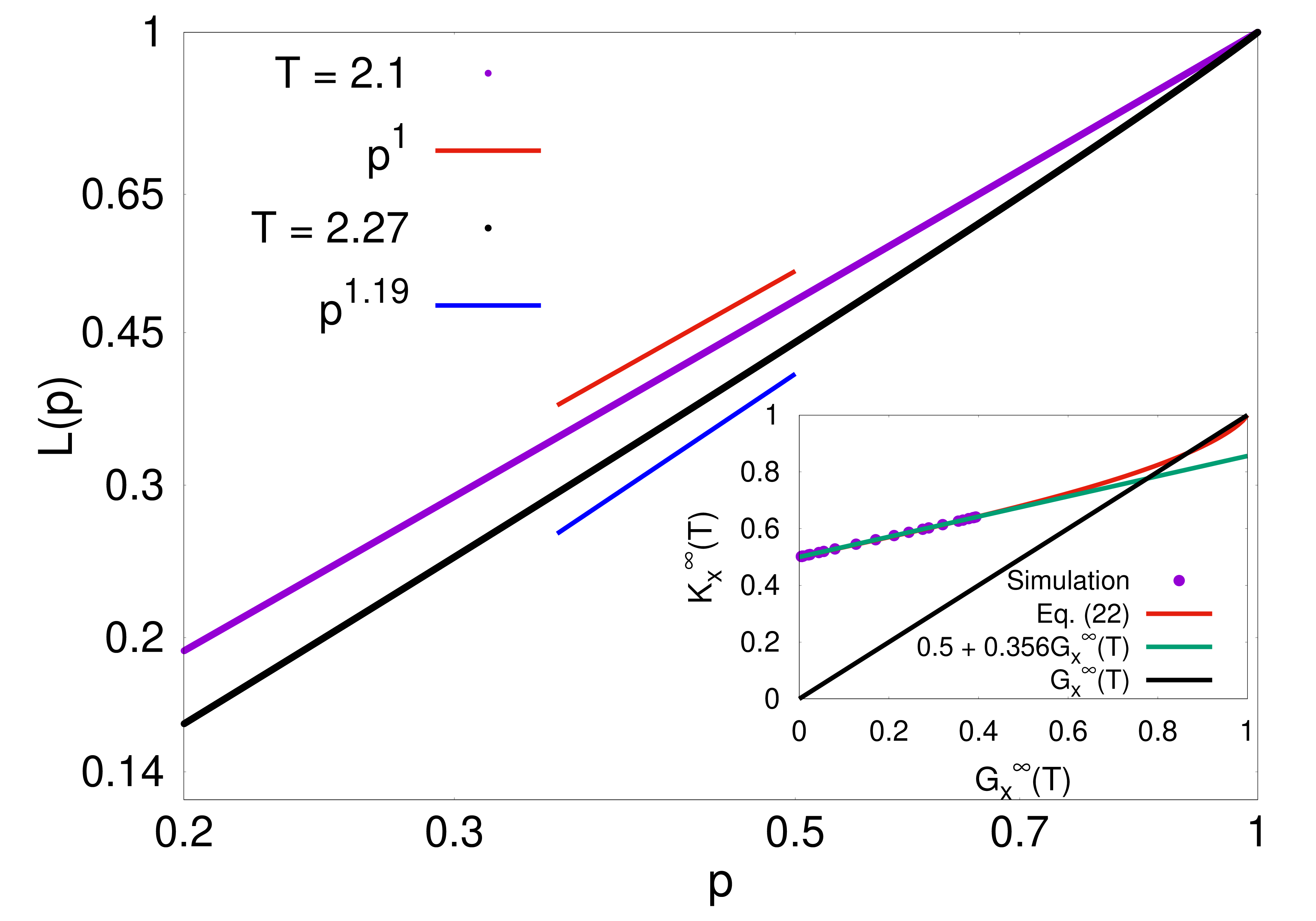} 
\caption{The Lorenz curve $\mathcal{L}(p)$ is plotted as a function of the population fraction $p$ for the two-dimensional Ising model at $T=2.27$ and $2.1$, with $L=96$ and at $t=10^5$. It follows the power-law form $\mathcal{L}(p) = p^{\gamma(T)}$, with $\gamma(2.1) \approx 1$ and $\gamma(2.27)\approx 1.19$ respectively. In the inset, the asymptotic Kolkata index $K_x^{\infty}(T)$ is plotted as a function of the asymptotic Gini index $G_x^\infty(T)$ for different temperatures, showing excellent agreement between the simulation results and Eq. (\ref{G-K rel}). The linear relation $K_x^{\infty}(T) = 0.5 + 0.357G_x^{\infty}(T)$ is also shown for comparison which gives a fairly good fit up to  $G_x^{\infty} < 0.6$, while the nonlinear curve intersects the line $K_x^{\infty} = G_x^{\infty}$ at $K_x^{\infty} = G_x^{\infty}\approx 0.86$ for $G_x^{\infty} < 1$.}
\label{lorenz_curve_near_critical_pt}
\end{figure}

\textit{Finite-noise behavior of the Gini index}: At finite noise, the exact form of the scaling function $\mathcal{F}(s,u)$ is unknown. Fig.  \ref{gini_vs_time_finite_T} shows the time evolution of $G_x(t)$ for different temperatures in the $2d$ Ising model. Away from criticality, $G_x$ vanishes in the long-time limit [inset of Fig. \ref{gini_vs_time_finite_T}], whereas closer to the critical point, it saturates at a nonzero value as shown in the main plot. We analyze the  Lorenz curves obtained from simulations at very long times. They are generally well described by the power law 
\begin{equation}
\label{finite_noise_lorenz_curve}
  \mathcal{L}(p) = p^{\gamma(\eta)},
\end{equation}
 with $\gamma(\eta) \simeq 1$ away from criticality, consistent with the vanishing Gini index and its asymptotic $1/t$ decay discussed earlier. In contrast, close to the critical point, we obtain a noise-dependent exponent $\gamma(\eta)>1$ [Fig. \ref{lorenz_curve_near_critical_pt}], leading to a finite asymptotic Gini index,
 \begin{equation}
\label{asymp_gini}
G_x(t\to \infty,\eta) = G_x^{\infty}(\eta)=\frac{\gamma(\eta)-1}{\gamma(\eta)+1}. 
\end{equation}
Figures \ref{gini_vs_time_finite_T} and \ref{lorenz_curve_near_critical_pt} show the results for the $2d$ Ising model.  Qualitatively similar behavior is observed in the BChS model. 

\begin{figure}[h]
\centering
\includegraphics[ width=\linewidth]{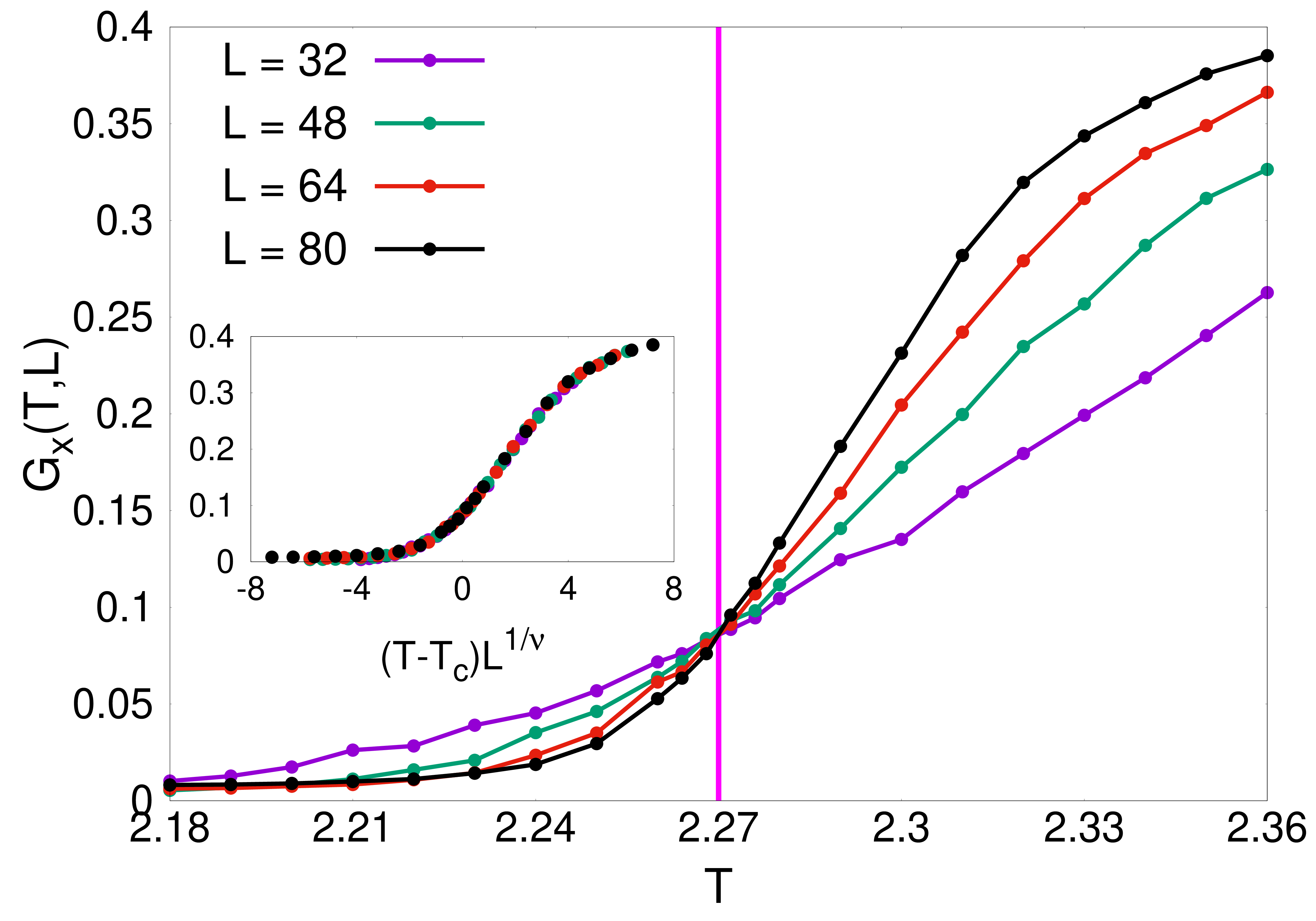} 
\caption{The Gini index $G_x(T,L)$ is plotted as a function of temperature $T$ near the critical point for different system sizes $L$ in the 2$d$ Ising model, with the curves intersecting at $T_c\simeq 2.27$, consistent with the eaxctly known critical temperature of the two-dimensional Ising model. In the inset, $G_x(T,L)$ is plotted against the scaled variable $(T-T_c)L^{1/\nu}$ with $\nu=1$, showing a  data collapse consistent with the scaling form in Eq. (\ref{Gini_FSS_criticality}).}
\label{gini_FSS}
\end{figure}

\textit{Critical behavior}: We next investigate the critical behavior of $G_x$ using its late-time values for different system sizes $L$. Fig. \ref{gini_FSS} shows configuration-averaged Gini index, $\langle G_x(T,L)\rangle$, evaluated at the latest simulation time for the $2d$ Ising model. Remarkably, the curves intersect at a common point, $T\simeq 2.27$,  which is very close to the  known critical temperature \cite{Onsager}. This demonstrates the sensitivity of the inequality in local spin histories to critical fluctuations. Further, since $G_x$ is dimensionless, we consider a Binder cumulant \cite{Binder} like  finite-size scaling form
\begin{equation}
\label{Gini_FSS_criticality}
    \langle G_x(T,L)\rangle = \mathcal{G}\left[(T-T_c)L^{\frac{1}{\nu}}\right],
\end{equation}
where $\nu$ is the correlation length exponent. Using the exact value $\nu=1$, for the 2$d$ Ising model, we obtain a good data collapse, as shown in the inset of Fig. \ref{gini_FSS}. 

Thus, the crossing and scaling collapse of $\langle G_x\rangle$ provide estimates of $T_c$ and $\nu$, respectively. Notably, $G_x$, constructed from the spatial distribution of virtual-walk displacements, purely local in nature, rather than a conventional order parameter, captures both equilibrium critical behavior and the non-equilibrium persistence discussed above. We find that the $2d$ BChS model also obeys the scaling form Eq. (\ref{Gini_FSS_criticality}), with estimates of the critical point and correlation-length exponent consistent with Ref. \cite{Sudip}.

\textit{Gini-Kolkata relation: }  Using Eq. (\ref{finite_noise_lorenz_curve}) as obtained from numerical simulations,  together with the asymptotic Gini index given in Eq. (\ref{asymp_gini}), we derive a nonlinear Gini-Kolkata relation
\begin{equation}
\label{G-K rel}
    [K_x^{\infty}(\eta)]^{\frac{1+G_x^{\infty}(\eta)}{1-G_x^{\infty}(\eta)}} = 1 - K_x^{\infty}(\eta).
\end{equation}
The above functional relation as well as  the $G_x$ and $K_x$ values obtained from simulations of the 2$d$  Ising model are plotted in the  inset of Fig. \ref{lorenz_curve_near_critical_pt} and shows excellent agreement. Here the  noise parameter $\eta =T$ acts as an implicit parameter along the curve.  This is also true for the BChS model, with the noise parameter $\rho$ replacing $T$. It is also noted that the relation is almost linear up to a certain point.  $G$ and $K$ coincide at a value $ \simeq 0.86$ (apart from the trivial case $G=K=1$ for $p=1$). 

In summary, we have identified different regimes of very similar behavior of the Gini index calculated on the basis of virtual walks for two very different models. In absence of noise, the Gini index is determined by the persistence exponent in the coarsening regime, at later times it is shown to have a $1/t$ behavior (also when the noise is far from its critical value). In the entire disordered phase, the value of $G_x$ is found to be unique and model independent. $G_x$ also captures the two stage evolution of the two dimensional BChS model.
Apart from showing that the Gini index, obtained from the fluctuations of a local variable, carries the signature of the phase transition, another significant result is the relation between the  Gini and Kolkata  indices obtained on the basis of the numerical results. 
In some earlier works, several forms of the Lorenz curve have been considered or derived \cite{arnab,asim2026,Basmann,Sarabia,das2026}, all indicating a sort of polynomial form. For our numerical results however, any attempt to fit a polynomial fails. Interestingly, the simple form in Eq. (\ref{finite_noise_lorenz_curve}) enables remarkable consistency with real data in the sense it shows a near linear relation up to $G_x \simeq 0.6$ and $G_x$ and $K_x$ coincide at $\simeq 0.86$ \cite{arnab}.  It may also be noted that Eq. (\ref{G-K rel}) is valid for any value of $\gamma$ characterising the  Lorenz curve, which shows that the relation between $G_x$ and $K_x$ is universal. It is not being claimed, however, that Eq. \ref{finite_noise_lorenz_curve} is a unique form of the Lorenz curve, but in the present study, where this variation has been obtained, the Gini-Kolkata relation can be exactly obtained for the entire range of $G$.  In our particular cases (Ising and BChS models), $G_x$ is restricted to a value $< \sqrt{2} -1$, which is obtained for the disordered phase. It could be possible to define a Gini index using a different variable that may permit it to have a larger value, however, the aim of the present paper is different. 
\textit{Acknowledgments}: The authors are grateful to Bikas K Chakrabarti for a critical reading of the manuscript. AP would like to acknowledge University Grant Commission (UGC), Govt. of India for financial support (NTA REFERENCE. NO.: 241610061476). 

\newpage 
\cleardoublepage

\onecolumngrid
\begin{center}
\textbf{\large Supplemental Material for\\
``On the utility of inequality measures  of  spin histories: universal features and more''}\\[5pt]

\begin{center}
 {\small Amit Pradhan$^{1}$ and Parongama Sen$^{1}$}  
\end{center}

\begin{center}
{\sl \footnotesize
$^{1}$Department of Physics, University of Calcutta, 92 Acharya Prafulla Chandra Road, Kolkata 700009}
\end{center}
\end{center}

\bigskip
\begin{quote}
This Supplemental Material provides detailed derivations of some of our main results of the paper. Moreover, it also provides additional discussions that support our finding as announced in the main text. 
\end{quote}

\vspace*{0.3cm}

\setcounter{equation}{0}
\renewcommand{\theequation}{S\arabic{equation}}
\setcounter{figure}{0}
\renewcommand{\thefigure}{S\arabic{figure}}
\setcounter{table}{0}
\setcounter{page}{1}
\setcounter{section}{0}
\setcounter{secnumdepth}{2}
\renewcommand{\thesection}{S\Roman{section}}
\renewcommand{\thepage}{\arabic{page}}
\makeatletter

\section{General Formulation of the Lorenz curve, Gini and Kolkata indices in terms of absolute and scaled absolute displacements}

Let $w = |x|\geq 0$ denote the absolute displacement of a virtual walker, which is treated as its local wealth. The corresponding wealth distribution is denoted by $P(w,t)$, normalized such that $\int_{0}^{t}P(w,t) dw = 1$, where the upper limit $t$ follows from the maximum possible displacement of a virtual walker at time $t$.

The cumulative population fraction $p(w,t)$, representing the fraction of walkers having wealth less than or equal to $w$, is given by
\begin{equation}
\label{population fraction}
    p(w,t) = \int_{0}^{w}P(w^{\prime},t)dw^{\prime}.
\end{equation}
Similarly, the corresponding cumulative wealth fraction, which defines the Lorenz curve, is obtained by taking the ratio of the total wealth accumulated by walkers with wealth up to $w$ to the total wealth of the entire population. Thus,
\begin{equation}
\label{Lorenz_curve_def}
    \mathcal{L}(w,t) = \frac{\int_{0}^{w}w^{\prime}P(w^{\prime},t)dw^{\prime}}{\int_{0}^{t}w^{\prime}P(w^{\prime},t)dw^{\prime}}.
\end{equation}
We conjecture that the displacement distribution $\tilde{P}(x,t)$ follows the two-variable scaling form given in Eq. (3) of the main text. Since $\tilde{P}(x,t)$ is symmetric about $x=0$, the corresponding wealth distribution, defined in terms of the absolute displacement $w = |x|$, is given by
\begin{equation}
    P(w,t) = 2\tilde{P}(|x|=w,t) = \frac{2}{b(t)}\mathcal{F}\left(\frac{w}{b(t)},\frac{t}{\tau}\right), \quad w\geq 0.
\end{equation}
Introducing the non-negative scaled displacement $y = w/b(t)\geq 0$ and defining $q(y,u) = 2\mathcal{F}(y,u)$, where $u = t/\tau$, we obtain
\begin{equation}
    P(w,t) = \frac{1}{b(t)}q(y,u).
\end{equation}
Substituting this scaling form of $P(w,t)$ into Eqs. (\ref{population fraction}) and (\ref{Lorenz_curve_def}), and changing the integration variable from $w^{\prime}$ to $z = w^{\prime}/b(t)$, we obtain the following expressions:
\begin{equation}
\label{popu_frac}
    p(y,u) = \int_{0}^{y} q(z,u) dz, \quad \mathcal{L}(y,u) = \frac{\int_{0}^{y}zq(z,u)dz}{\int_{0}^{y_{max}}zq(z,u)dz},
\end{equation}
where $y_{max} = w_{max}/b(t) = t/b(t)$, since the maximum possible displacement at time $t$ is $w_{max} = t$ (for unit walker speed). These expressions give the cumulative population fraction and the Lorenz curve, respectively, in terms of the scaled wealth distribution. They correspond to Eq. (5) of the main text.

The Gini index is defined in terms of the Lorenz curve as
\begin{equation}
\label{Def_Gini}
G_x = 1-2\int_0^1 \mathcal{L}(p)\,dp.
\end{equation}
Since the cumulative population fraction satisfies $dp = q(y,u) dy$, we can change the integration variable from $p$ to $y$, obtaining
\begin{equation}
\label{Gini_gen_formula}
  G_x(u) = 1 - 2 \int_{0}^{y_{max}}  \mathcal{L}(y,u)q(y,u)dy.
\end{equation}
This gives the expression for the Gini index in terms of the scaled wealth distribution, as presented in Eq. (6) of the main text.

We next consider the Kolkata index $K_x(u)$, which is defined by the condition
\begin{equation}
    \mathcal{L}(K_x,u) = 1 - K_x(u).
\end{equation}
In other words, at the Kolkata point, the fraction $K_x$ of the population possesses the fraction $1-K_x$ of the total wealth. Let $y_K$ denote the scaled displacement corresponding to this point. The Kolkata index can then be expressed as
\begin{equation}
\label{S7}
    K_x(u) = p(y_K,u) = \int_{0}^{y_K} q(z,u) dz,
\end{equation}
where $y_K$ is determined by the condition $\mathcal{L}(y_K,u) = 1-K_x(u)$. Substituting the expressions for $p(y,u)$ and $\mathcal{L}(y,u)$ [Eq. (\ref{popu_frac})], we obtain the following transcendental equation for $y_K$:
\begin{equation}
    \int_{0}^{y_K}q(z,u)dz = 1-\frac{\int_{0}^{y_K}zq(z,u)dz}{\int_{0}^{y_{max}}zq(z,u)dz}.
\end{equation}
Solving this equation determines the Kolkata point $y_K$. The corresponding Kolkata index is then obtained by substituting this solution into Eq. (\ref{S7}).

\section{Gini and Kolkata plateaus in the early-time coarsening regime at zero noise}

We consider the early-time coarsening regime of the Ising and BChS models in the absence of noise, corresponding to $T=0$ and $\rho=0$, respectively. In this regime, $t\ll\tau\sim L^2$, or $u\ll1$, and the scaling function becomes independent of $u$ and takes the persistence-controlled form \cite{drouffe,amit2026}
\begin{equation}
    \mathcal{F}(s,u\to 0) = F_{\text{coars}}(s) =  A(1-s^2)^{\theta-1}, \quad |s|\leq 1,
    \label{scaling_pers}
\end{equation}
where $\theta$ is the persistence exponent. Since, in this regime, the characteristic displacement scale grows ballistically as $b(t) \sim t$ \cite{drouffe,amit2026}, the upper cutoff of the scaled displacement becomes $y_{max} = 1$. The normalization constant $A$ is given by
\begin{equation}
    A = \frac{1}{2\int_{0}^{1}(1-z^2)^{\theta-1} dz},
\end{equation}
by using Eq. (4) of the main text.

Substituting Eq. (\ref{scaling_pers}) into Eq. (\ref{popu_frac}), we obtain the cumulative population fraction
\begin{equation}
\label{pop_frac}
    p(y) = \frac{\int_{0}^{y}(1-z^2)^{\theta-1}dz}{\int_{0}^{1}(1-z^2)^{\theta-1}dz} = I_{y^2}\left(\frac{1}{2},\theta\right),
\end{equation}
where $I_x(a,b)$ is the regularized incomplete beta function, defined as
\begin{equation}
    I_x(a,b) = \frac{1}{\beta\left(a,b\right)}\int_{0}^{x}t^{a-1}(1-t)^{b-1}dt,
\end{equation}
with $\beta(a,b)=\Gamma(a)\Gamma(b)/\Gamma(a+b)$.

The corresponding Lorenz curve is
\begin{equation}
\label{parametric_Lorenz_curve}
    \mathcal{L}(y) = \frac{\int_{0}^{y}z(1-z^2)^{\theta-1}dz}{\int_{0}^{1}z(1-z^2)^{\theta-1}dz}.
\end{equation}
Using the substitution $w=1-z^2$, the numerator and denominator become
\begin{equation}
   \int_{0}^{y} z(1-z^2)^{\theta-1}dz = \frac{1}{2\theta}[1-(1-y^2)^{\theta}],
\end{equation}
and
\begin{equation}
    \int_{0}^{1}z(1-z^2)^{\theta-1}dz = \frac{1}{2\theta}.
 \end{equation}
 Therefore,
 \begin{equation}
 \label{S16}
     \mathcal{L}(y) = 1 - (1-y^2)^{\theta},
 \end{equation}
 which is the parametric Lorenz curve given in Eq. (10) of the main text.

Using the inverse regularized incomplete beta function $y^2 = I_p^{-1}(1/2,\theta)$, we obtain the Lorenz curve directly as a function of $p$
\begin{equation}
    \mathcal{L}(p) = 1-\left[1-I_p^{-1}\left(\frac{1}{2},\theta\right)\right]^{\theta}.
\end{equation}
Next, Substituting the expressions of $\mathcal{L}(y)$ [Eq. (\ref{S16})] and $q(y) = 2\mathcal{F}(y)$ [Eq. (\ref{scaling_pers})] into Eq. (\ref{Gini_gen_formula}), we obtain
\begin{equation}
    G_x^{(0)} = 1-\frac{2}{C}\int_{0}^{1}[1-(1-y^2)^{\theta}](1-y^2)^{\theta-1}dy,
\end{equation}
where $C = \int_{0}^{1}(1-z^2)^{\theta-1}dz$.

Expanding the integral, we get
\begin{equation}
    G_x^{(0)} = 1 - \frac{2}{C}\left[\int_{0}^{1}(1-y^2)^{\theta-1}dy - \int_{0}^{1}(1-y^2)^{2\theta-1}dy\right].
\end{equation}
Since the first integral is equal to $C$,
\begin{equation}
    G_x^{(0)} = -1 + \frac{2}{C} \int_{0}^{1} (1-y^2)^{2\theta-1}dy.
\end{equation}
Using the substitution $t = y^2$ and the beta-function identity, we have $C = 1/2 \beta(1/2,\theta) $ and 
\begin{equation}
   \int_{0}^{1} (1-y^2)^{2\theta-1}dy = \frac{1}{2}\beta\left(\frac{1}{2},2\theta\right). 
\end{equation}
Therefore,
\begin{equation}
    G_x^{(0)} =2 \frac{\beta\left(\frac{1}{2},2\theta\right)}{\beta\left(\frac{1}{2},\theta\right)} - 1.
\end{equation}
Finally, expressing the beta functions in terms of gamma functions, we obtain
\begin{equation}
\label{Gini_exp_T=0}
    G_x^{(0)} = 2\frac{\Gamma(2\theta)\Gamma\left(\theta+\frac{1}{2}\right)}{\Gamma\left(2\theta+\frac{1}{2}\right)\Gamma(\theta)}-1,
\end{equation}
which is Eq. (11) of the main text.

The Kolkata index follows from its defining relation, $\mathcal{L}(K_x^{(0)}) = 1-K_x^{(0)}$. Using the Parametric Lorenz curve in Eq. (\ref{S16})
\begin{equation}
\label{K_x_exp}
    K_x^{(0)} = (1-y_K^2)^\theta,
\end{equation}
where $y_K$ is determined from Eq. (\ref{S7})
\begin{equation}
\label{K_x_trans_eq}
    \frac{\int_{0}^{y_K}(1-z^2)^{\theta-1}dz}{\int_{0}^{1}(1-z^2)^{\theta-1}dz} = (1-y_K^2)^\theta.
\end{equation} 
For a given persistence exponent $\theta$, solving Eq. (\ref{K_x_trans_eq}) numerically gives $y_K$. Substituting this value into Eq. (\ref{K_x_exp}), we obtain the plateau value of the Kolkata index.

\section{$1/t$ Late-time Gini decay at zero noise as well as far from critical point}

At sufficiently late times, $t\gg \tau$, or equivalently $u = t/\tau\gg 1$, the distribution of absolute displacement becomes sharply concentrated around its typical value $|x|_{\text{typ}} = m_{eq}(\eta)t$ \cite{drouffe,amit2026,Kathakali2024}, where $\eta$ represents the noise parameter of the respective system. This behavior occurs at zero noise as well as sufficiently far below the critical point. To characterize the fluctuations around this typical displacement, we introduce the boundary-layer variable $r = (m_{eq}(\eta)t-|x|)/\tau = u(y_0-y)$ where $y_0 = m_{eq}(\eta)$. 

In the late-time limit, the distribution of this rescaled variable approaches a normalized limiting distribution $\phi(r)$, which becomes independent of $u$. Consequently, the probability distribution of $y=|x|/t$ takes the asymptotic form 
\begin{equation}
\label{S28}
    q(y,u) = u\phi[u(y_0-y)] = u\phi(r).
\end{equation}
The prefactor $u$ arises from the Jacobian of the transformation and ensures the normalization of $q(y,u)$, provided that $\phi(r)$ is normalized.

We now substitute Eq. (\ref{S28}) into the definition of the Lorenz curve in Eq. (\ref{popu_frac}) and using the transformation $s = u(y_0-z)$, we have $z = y_0 - s/u$ and $dz = -ds/u$. Therefore, the numerator becomes
\begin{equation}
    \int_{0}^{y} zq(z,u) dz = \int_{r}^{\infty}\left(y_0-\frac{s}{u}\right)\phi(s) ds = y_0\int_{r}^{\infty}\phi(s) ds - \frac{1}{u}\int_{r}^{\infty}s\phi(s) ds.
\end{equation}
Similarly, the denominator becomes
\begin{equation}
   \int_{0}^{1} zq(z,u) dz = \int_{-\infty}^{\infty}\left(y_0-\frac{s}{u}\right)\phi(s) ds = y_0 - \frac{\langle r\rangle}{u}.
\end{equation}
where we have used the normalization condition $\int_{\infty}^{\infty}\phi(s) ds = 1$ and defined the first moment of the limiting distribution as $\langle r\rangle = \int_{-\infty}^{\infty}s\phi(s) ds$. Introducing the functions $A(r) = \int_{r}^{\infty}\phi(s) ds$, $B(r) = \int_{r}^{\infty} s\phi(s) ds$, the Lorenz curve can be expressed as 
\begin{equation}
    \mathcal{L}(r,u) = \frac{\left[y_0A(r) - \frac{B(r)}{u}\right]}{\left[y_0 - \frac{\langle r \rangle}{u}\right]}.
\end{equation}
Dividing the numerator and denominator by $y_0$ and expanding the denominator in powers of $1/(uy_0)$, we obtain
\begin{equation}
    \mathcal{L}(r,u) = \left[A(r) - \frac{B(r)}{uy_0}\right]\left[1 + \frac{\langle r \rangle}{uy_0} + \mathcal{O}((uy_0)^{-2})\right].
\end{equation}
Retaining terms up to first order in $y_0$, we finally obtain
\begin{equation}
\label{S32}
    \mathcal{L}(r,u) = A(r) + \frac{1}{uy_0}[\langle r\rangle A(r) - B(r)] + \mathcal{O}[(uy_0)^{-2}].
\end{equation}
Next, substituting Eq. (\ref{S28}) into the cumulative distribution function in Eq. (\ref{pop_frac}), and using the same change of variables, we obtain 
\begin{equation}
    p(y,u) = \int_{r}^{\infty}\phi(s) ds = A(r).
\end{equation}
Thus, $r$ can be expressed as a function of $p$, denoted by $r(p)$, satisfying $A[r(p)] = p$. Using this relation in Eq. (\ref{S32}), the Lorenz curve becomes
\begin{equation}
    \mathcal{L}(p,u) = p + \frac{1}{uy_0}\left[\langle r\rangle p - B\left(r(p)\right)\right] + \mathcal{O}\left[(uy_0)^{-2}\right],
\label{lp_lownoise}
\end{equation}
which is Eq. (14) of the main text. Equation (\ref{lp_lownoise}) shows that the leading-order contribution to the Lorenz curve is simply $\mathcal{L}(p,u) = p$, corresponding to the line of perfect equality and hence a vanishing Gini index. Therefore, to obtain the leading nonzero contribution, we retain the next-order correction of $\mathcal{O}(1/u)$.

Substituting Eq. (\ref{S28}) into Eq. (\ref{S7}) and using the transformation $r = u(y_0-y)$, we obtain
\begin{equation}
    G_x(u) = 1 - 2\int_{-\infty}^{\infty}A(r)\phi(r) dr - \frac{2}{uy_0}\int_{-\infty}^{\infty}[\langle r\rangle A(r) - B(r)]\phi(r) dr + \mathcal{O}[(uy_0)^{-2}].
\end{equation}
Since $A(r) = \int_{r}^{\infty} \phi(s) ds$, we have
\begin{equation}
    \int_{-\infty}^{\infty}A(r)\phi(r) dr = \int_{-\infty}^{\infty}\phi(r)\left[\int_{r}^{\infty}\phi(s) ds\right] dr = \frac{1}{2}.
\end{equation}
Hence, the leading-order contribution vanishes, and we are left with
\begin{equation}
\label{S38}
    G_x(u) = -\left(\frac{2}{uy_0}\right)I + \mathcal{O}[(uy_0)^{-2}],
\end{equation}
where 
\begin{equation}
    I = \int_{-\infty}^{\infty}[\langle r\rangle A(r) - B(r)]\phi(r) dr.
\end{equation}
Using the definitions of $A(r)$, $B(r)$, and $\langle r\rangle$, we can write
\begin{equation}
   I = \langle r\rangle \int_{-\infty}^{\infty} \phi(r)\left[\int_{r}^{\infty}\phi(s)ds\right]dr - \int_{-\infty}^{\infty}\phi(r)\left[\int_{r}^{\infty}s\phi(s)ds\right]dr.
\end{equation}
The first integral is simply $\langle r\rangle/2$. Therefore, 
\begin{equation}
    I = \frac{\langle r\rangle}{2} - \int_{-\infty}^{\infty}\phi(r)\left[\int_{r}^{\infty}s\phi(s)ds\right]dr.
\end{equation}
Defining, $J = \int_{-\infty}^{\infty}\phi(r)\left[\int_{r}^{\infty}s\phi(s)ds\right]dr$, we have $I = \langle r\rangle/2 - J$. We now evaluate $J$. writing it as a double integral, we obtain
\begin{equation}
    J = \int_{-\infty}^{\infty}dr\int_{r}^{\infty}ds \quad s\phi(r)\phi(s).
\end{equation}
The integration region is defined by $s\geq r$. Interchanging the order of integration, the same region can be described by first integrating over $r$, which runs from $-\infty$ to $s$. Thus,
\begin{equation}
  J = \int_{-\infty}^{\infty}ds\int_{-\infty}^{s}dr \quad s\phi(r)\phi(s).  
\end{equation}
Now, simply interchanging the names of the dummy variables $r$ and $s$, we obtain another expression for the same integral:
\begin{equation}
   J = \int_{-\infty}^{\infty}dr\int_{-\infty}^{r}ds \quad r\phi(r)\phi(s).
\end{equation}
Adding this expression to the original expression for $J$, we get
\begin{equation}
    2J = \int_{-\infty}^{\infty}dr\int_{r}^{\infty}ds \quad s\phi(r)\phi(s) + \int_{-\infty}^{\infty}dr\int_{-\infty}^{r}ds \quad r\phi(r)\phi(s).
\end{equation}
The first integral covers the region $s\geq r$, while the second covers the region $s\leq r$. Together, these two regions cover the entire $(r,s)$ plane, apart from the diagonal $r=s$, which does not contribute to the integral. We can therefore rewrite the above expression as
\begin{equation}
   2J = \int_{-\infty}^{\infty}dr\int_{-\infty}^{\infty}ds \quad s\phi(r)\phi(s) - \int_{-\infty}^{\infty}dr\int_{-\infty}^{r}ds \quad (s-r)\phi(r)\phi(s). 
\end{equation}
Here, in the region $s\leq r$, we have used $r = s - (s - r)$ to express the second contribution in terms of the integrand $s\phi(r)\phi(s)$.

Using the normalization of $\phi(r)$, the first double integral becomes
\begin{equation}
   \int_{-\infty}^{\infty}dr\int_{-\infty}^{\infty}ds \quad s\phi(r)\phi(s) = \left[\int_{-\infty}^{\infty}\phi(r) dr\right]\left[\int_{-\infty}^{\infty}s\phi(s) ds\right] = \langle r\rangle.
\end{equation}
Consequently
\begin{equation}
    2J = \langle r\rangle + \int_{-\infty}^{\infty}dr\int_{-\infty}^{r}ds (r-s)\phi(r)\phi(s)
\end{equation}
The remaining double integral covers the region $s\leq r$. Since the integrand $|r-s|\phi(r)\phi(s)$ is symmetric under the exchange of $r$ and $s$, this triangular region contributes exactly half of the integral over the entire plane. Hence,
\begin{equation}
   \int_{-\infty}^{\infty}dr\int_{-\infty}^{r}ds (r-s)\phi(r)\phi(s) = \frac{1}{2} \int_{-\infty}^{\infty}\int_{-\infty}^{\infty}|r-s|\phi(r)\phi(s) dr ds.
\end{equation}
Substituting this result, we finally obtain
\begin{equation}
    J = \frac{\langle r\rangle}{2} + \frac{1}{4}\int_{-\infty}^{\infty}\int_{-\infty}^{\infty}|r-s|\phi(r)\phi(s) dr ds.
\end{equation}
Therefore
\begin{equation}
\label{S51}
    I = \frac{\langle r\rangle}{2} - J = -\frac{1}{4}\int_{-\infty}^{\infty}\int_{-\infty}^{\infty}|r-s|\phi(r)\phi(s) dr ds.
\end{equation}
Defining
\begin{equation}
    C_{\phi} = \frac{1}{2}\int_{-\infty}^{\infty}\int_{-\infty}^{\infty}|r-s|\phi(r)\phi(s) dr ds,
\end{equation}
and by substituting Eq. (\ref{S51}) into Eq. (\ref{S38}), we finally obtain
\begin{equation}
    G_x(u) = \frac{c_{\phi}}{uy_0} + \mathcal{O}\left[(uy_0)^{-2}\right].
\end{equation}
Recalling that $u = t/\tau$ and $y_0 = m_{eq}(\eta)$, the above expression can be rewritten in terms of time as
\begin{equation}
\label{steady state Gini}
    G_x(t) = C_{\phi}\frac{\tau}{m_{eq}(\eta)t} + \mathcal{O}\left[\frac{\tau^2}{(m_{eq}(\eta))^2t^2}\right].
\end{equation}
which is Eq. (15) of the main text. Thus, the Gini index exhibits an asymptotic $1/t$ decay, with the amplitude determined by the limiting boundary-layer distribution $\phi(r)$.

The above derivation establishes the $1/t$ late-time decay of the Gini index under the assumption that the distribution of absolute displacements becomes sharply concentrated around its typical value. This assumption is satisfied at zero noise, where the displacement distribution becomes increasingly narrow at late times \cite{drouffe,amit2026,Kathakali2024}, as well as at finite noise sufficiently far away from the critical point. In these regimes, the fluctuations around the typical displacement can be described by a time-independent limiting distribution of the rescaled boundary-layer variable $r$. Consequently, the above asymptotic analysis remains applicable. The numerical results presented in Fig. (1), inset of Fig. (2) and main plot of Fig. (3) of the main text support this prediction and demonstrate the $1/t$ decay of the Gini index in these regimes.

In contrast, close to the critical point, the distribution of absolute displacements $|x|$ (or equivalently, the scaled displacement $y$) remains broad even at large times \cite{drouffe,amit2026,Kathakali2024}. Therefore, the assumption of a sharply concentrated distribution underlying the present asymptotic analysis is no longer satisfied. For this regime, we rely entirely on the numerical results presented in main plot of Fig. (2) and (3) of the main text to characterize the behavior of the Gini index.

\section{Gini and Kolkata indices in the disordered phase}

We now consider the disordered phase, corresponding to $T>T_c$ in the Ising model and $\rho>\rho_c$ in the BChS model. In this regime, the local variables exhibit short-ranged, exponentially decaying temporal correlations, characterised by a finite correlation time $\tau_c$ independent of the system size. Consequently, for $t\gg \tau_c$, the virtual walkers exhibit ordinary diffusive motion, with the characteristic displacement scale growing as $b(t) \sim t^{1/2}$. The displacement distribution therefore approaches the Gaussian form \cite{drouffe,amit2026,Kathakali2024}
 \begin{equation}
    \tilde{P}(x,t) = \frac{1}{\sqrt{4\pi Dt}}\exp\left(-\frac{x^2}{4Dt}\right),
\end{equation}
where $D$ is the effective diffusion constant. Comparing this expression with the general scaling form  $\tilde{P}(x,t) = 1/b(t)\mathcal{F}(s,u)$, where $s = x/b(t)$ and $u = t/\tau$ , we obtain
\begin{equation}
    \mathcal{F}(s,u) = \frac{1}{\sqrt{\pi}}e^{-s^2},
\end{equation}
with $s = x/\sqrt{4Dt}$. The scaling function is explicitly independent of the second scaling variable $u$, although its argument $s$ depends implicitly on time through the characteristic displacement scale $b(t)$.

To calculate the inequality measures, we consider the absolute displacement $w = |x|$ and introduce the non-negative scaled variable $y = w/b(t) = w/\sqrt{4Dt}$. Since the maximum possible displacement of a walker with unit speed is $w_{max} = t$, the scaled displacement at finite time is bounded by
\begin{equation}
    0\leq y\leq y_{max}(t) =\frac{t}{\sqrt{4Dt}} = \sqrt{\frac{t}{4D}}.
\end{equation}
The probability distribution of the scaled absolute displacement is given by $q(y,t) = 2\mathcal{F}(y,t)$. In the Gaussian approximation, it takes the form $q(y,t) = (2/\sqrt{\pi}) e^{-y^2}$. At finite time, the distribution is normalized over its accessible interval $[0,y_{max}]$. Accordingly, the normalized distribution becomes
\begin{equation}
    q(y,t) = \frac{2}{\sqrt{\pi}}\frac{e^{-y^2}}{\text{erf}(y_{max})}, \quad 0\leq y\leq y_{max}.
\end{equation}
Here, $\text{erf}$ denotes the error function. In the asymptotic diffusive limit $t\to \infty$, $y_{max} \to \infty$ and $\text{erf}(y_{max}) \to 1$, recovering the standard half-Gaussian distribution.

Using the definition of the cumulative population fraction given in Eq. (\ref{popu_frac}), we obtain
\begin{equation}
\label{S57}
    p(y,t) = \frac{2}{\sqrt{\pi}\text{erf}(y_{max})}\int_{0}^{y}e^{-z^2} dz = \frac{\text{erf}(y)}{\text{erf}(y_{max})}.
\end{equation}
Similarly, substituting the above distribution into the Lorenz-curve definition in Eq. (\ref{popu_frac}), we get
\begin{equation}
    \mathcal{L}(y,t) = \frac{\int_{0}^{y}ze^{-z^2}dz}{\int_{0}^{y_{max}}ze^{-z^2}dz}.
\end{equation}
Using,  $\int_{0}^{y}ze^{-z^2}dz = \frac{1}{2}\left[1-e^{-y^2}\right]$, we arrive at
\begin{equation}
\label{S60}
    \mathcal{L}(y,t) = \frac{1-e^{-y^2}}{1-e^{-y_{max}^2}}.
\end{equation}
Substituting Eq. (\ref{S57}) and (\ref{S60}) into the expression of Gini index [Eq. (\ref{Gini_gen_formula})], we obtain
\begin{equation}
    G_x(t) = 1 - \frac{4}{\sqrt{\pi}\left[1-e^{-y_{max}^2}\right][\text{erf}(y_{max})]}\int_{0}^{y_{max}}\left[e^{-y^2}-e^{-2y^2}\right]dy
\end{equation}
Using the identity
\begin{equation}
    \int_{0}^{A}e^{-az^2}dz = \frac{\sqrt{\pi}}{2\sqrt{a}}\text{erf}(\sqrt{a}A),
\end{equation}
the Gini index can be expressed explicitly as
\begin{equation}
\label{S64}
    G_x(t) = 1 - \frac{2}{\left[1-e^{-y_{max}^2}\right][\text{erf}(y_{max})]}\left[\text{erf}(y_{max})-\left(\frac{1}{\sqrt{2}}\right)\text{erf}(\sqrt{2}y_{max})\right].
\end{equation}
Finally, in the asymptotic limit $t\to \infty$, the upper bound $y_{max}$ diverges. Consequently, $\text{erf}(y_{max})\to 1$ and $e^{-y_{max}^2}\to 0$. Equation (\ref{S64}) then reduces to
\begin{equation}
    G_x(\infty) = 1- 2\left(1-\frac{1}{\sqrt{2}}\right)= \sqrt{2}-1 \simeq 0.4142.
\end{equation}
Having obtained the asymptotic value of the Gini index, we now turn to the Kolkata index $K_x$. In the asymptotic limit $t\to \infty$, the scaled displacement distribution approaches $q(y) = (2/\sqrt{\pi})e^{-y^2}$, and the corresponding cumulative population fraction is $p(y) = \text{erf}(y)$. The Lorenz curve consequently takes the asymptotic form $\mathcal{L}(y) = 1-e^{-y^2}$. Using $y = \text{erf}^{-1}(p)$, we can express it in terms of the population fraction as
\begin{equation}
    \mathcal{L}(p) = 1 - e^{-[\text{erf}^{-1}(p)]^2}.
\end{equation}
The Kolkata index $K_x$ is defined by the condition $\mathcal{L}(K_x) = 1-K_x$. Substituting the above asymptotic expression for the Lorenz curve, we obtain
\begin{equation}
     K_x = e^{-(\text{erf}^{-1}K_x)^2}.
\end{equation}
Numerically solving this equation gives the asymptotic value $K_x \simeq 0.648$.


\begin{thebibliography}{99}



\bibitem{Gini}
C. Gini, {\em Measurement of inequality of incomes}, Econ. J. {\bf 31}, 124-126 (1921).

\bibitem{Bikash}
B. K. Chakrabarti, A. Chakraborti, S. R. Chakravarty, and A. Chatterjee, {\em Econophysics of Income and Wealth Distributions} (Cambridge University Press, Cambridge, 2013).

\bibitem{Asim}
A. Ghosh, N. Chattopadhyay, and B. K. Chakrabarti, {\em Inequality in societies, academic institutions and science journals: Gini and k-indices}, Physica (Amsterdam) {\bf 410A}, 30 (2014).

\bibitem{Arnab}
A. Chatterjee, A. Ghosh, J-i. Inoue, B. KVicsek model, has been demonstrated [12, 14].. Chakrabarti, {\em Social inequality: from data to statistical physics modeling}, J. Phys.: Conf. Ser. {\bf 638} 012014 (2015).

\bibitem{Lorenz}
M. O. Lorenz, {\em Methods of measuring the concentration of wealth}, Publ. Am. Stat. Assoc. {\bf 9}, 209 (1905).

\bibitem{joseph}
B. Joseph, B. K. Chakrabarti, {\em Variation of Gini and Kolkata indices with saving propensity in the Kinetic Exchange model of wealth distribution: An analytical study}, Physica A: Statistical Mechanics and its Applications {\bf 594}, 127051 (2022).

\bibitem{Suchismita}
S. Banerjee, S. Biswas, B. K. Chakrabarti, A. Ghosh, M. Mitra, {\em Sandpile Universality in Social Inequality: Gini and Kolkata Measures}, Entropy 25(5), 735 (2023).



\bibitem{Ruz}
S. N. Ruz, {\em Amazing aspects of inequality indices (Gini and Kolkata Index) of COVID-19 confirmed cases in India}, Physica A: Statistical Mechanics and its Applications {\bf 632}, 129346 (2023).

\bibitem{arnab}
A. Chatterjee, A. Ghosh, B. K. Chakrabarti, {\em Socio-economic inequality: Relationship between Gini and Kolkata indices}, Physica A: Statistical Mechanics and its Applications {\bf 466}, 583-595 (2017).

\bibitem{asim2026}
A. Ghosh, B. K. Chakrabarti, {\em Relations between the inequality indices Gini, Pietra, and Kolkata: Theory and data analysis}, Phys. Rev. E {\bf 114}, 024302 (2026).

\bibitem{Soumyajyoti}
S. Das, S. Biswas, {\em Critical Scaling through Gini Index}, Phys. Rev. Lett. {\bf 131}, 157101 (2023).


\bibitem{soumyaditya}
S. Das, S. Biswas, A. Chakraborti, B. K. Chakrabarti, {\em Finding critical points and correlation length exponents using finite size scaling of Gini index}, Phys. Rev. E {\bf 109}, 024121 (2024).

\bibitem{Kandalam}
R. Kandalam, S. Das, S. Dey, {\em The phase-transition in the Vicsek model through Gini index}, Physica A: Statistical Mechanics and its Applications {\bf 685}, 131274 (2026).

\bibitem{Das2025}
S. Das, S. Biswas, {\em Universal Critical Phase Diagram Using Gini Index}, Journal of the Physical Society of Japan, 94, 104004 (2025).


\bibitem{Drouffe}
 J. M. Drouffe and C. Godrèche, {\em Temporal correlations and persistence in the kinetic Ising model: the role of temperature}, Eur. Phys. J. B {\bf 20}, 281 (2001).
 
\bibitem{Amit}
A. Pradhan, P. Sen, S. Seth, {\em Virtual walks in the Ising model: Finite-time scaling}, Phys. Rev. E {\bf 113}, 044103 (2026).

\bibitem{Kathakali}
K. Biswas and P. Sen, {\em Virtual walks and phase transitions in the two-dimensional Biswas-Chatterjee–Sen model with extreme switches}, Phys. Rev. E {\bf 110}, 024105 (2024).

\bibitem{Pratik}
P. Mullick, P. Sen, {\em Virtual walks in spin space: A study in a family of two-parameter models}, Phys. Rev. E {\bf 97}, 052122 (2018).

\bibitem{Surajit}
S. Saha and P. Sen, {\em Virtual walks inspired by a mean-field kinetic exchange model of opinion dynamics}, Philos Trans A {\bf 380}, 20210168 (2022).

\bibitem{BChSreview}
S. Biswas, A. Chatterjee, P. Sen, S. Mukherjee, B. K. Chakrabarti, {\em Social dynamics through kinetic exchange: the BChS model}, Front. Phys. 11:1196745 (2023).

\bibitem{Glauber}
R. J. Glauber, {\em Time-Dependent Statistics of the Ising Model}, J. Math. Phys. 4, 294-307 (1963).

 \bibitem{Derrida}
 B. Derrida, V. Hakim, V. Pasquir, {\em Exact First-Passage Exponents of 1D Domain Growth: Relation to a Reaction-Diffusion Model}, Phys. Rev. Lett. {\bf 75}, 751 (1995).

\bibitem{Jain}
S. Jain, H. Flynn, {\em Scaling and persistence in the two-dimensional Ising model}, J. Phys. A: Math. Gen. {\bf 33} 8383 (2000).

\bibitem{Blanchard}
T. Blanchard, L. F. Cugliandolo, M. Picco, {\em Persistence in the two dimensional ferromagnetic Ising model}, J. Stat. Mech. P12021 (2014).

\bibitem{Sudip}
S. Mukherjee, S. Biswas, P. Sen, {\em Long route to consensus: Two-stage coarsening in a binary choice voting model}, Phys. Rev. E {\bf 102}, 012316 (2020).

\bibitem{Onsager}
L. Onsager, {\em Crystal statistics. I. A two-dimensional model with an order-disorder transition}, Phys. Rev. {\bf 65}, 117 (1944).

\bibitem{Binder}
K. Binder, {\em Finite size scaling analysis of ising model block distribution functions}, Z. Phys. B {\bf 43}, 119-140 (1981).

\bibitem{Sudip}
S. Mukherjee, A. Chatterjee, {\em Disorder-induced phase transition in an opinion dynamics model: Results in two and three dimensions}, Phys. Rev. E {\bf 94}, 062317 (2016).

\bibitem{Basmann}
R. L. Basmann, K. J. Hayes, D. J. Slottje, J. D. Johnson, {\em A general functional form for approximating the Lorenz curve}, Journal of Econometrics {\bf 43}, 77–90 (1990).

\bibitem{Sarabia}
J. M. Sarabia, F. Prieto, M. Sarabia, {\em Revisiting a functional form for the Lorenz curve}, Economics Letters {\bf 107}, 249–252 (2010).

\bibitem{das2026}
S. Das, S. Biswas, {\em Exponent Spectrum of Lorenz Curves and Its Relation to a System’s Heterogeneity}, Entropy, {\bf 28}(7), 799 (2026).
\end{thebibliography}

\begin{thebibliography}{99}

\bibitem{drouffe}
 J. M. Drouffe and C. Godrèche, {\em Temporal correlations and persistence in the kinetic Ising model: the role of temperature}, Eur. Phys. J. B {\bf 20}, 281 (2001).
 
\bibitem{amit2026}
A. Pradhan, P. Sen, S. Seth, {\em Virtual walks in the Ising model: Finite-time scaling}, Phys. Rev. E {\bf 113}, 044103 (2026).

\bibitem{Kathakali2024}
K. Biswas and P. Sen, {\em Virtual walks and phase transitions in the two-dimensional Biswas-Chatterjee–Sen model with extreme switches}, Phys. Rev. E {\bf 110}, 024105 (2024).

\end{thebibliography}
\end{document}